\documentclass[prc,aps,longbibliography,twocolumn,11pt,a4paper,superscriptaddress,nofootinbib,fleqn,floatfix,tightenlines,eqsecnum]{revtex4-1}
\usepackage[utf8]{inputenc}
\usepackage{amsmath,amssymb}
\usepackage{graphicx}
\usepackage{booktabs}
\usepackage{array}
\usepackage{geometry}
\usepackage{xcolor}
\DeclareRobustCommand{\revision}[1]{{\color{black}#1}}
\usepackage{indentfirst}
\usepackage[hidelinks]{hyperref}
\makeatletter
\def\@bibdataout@aps{%
  \immediate\write\@bibdataout{%
    @CONTROL{apsrev41Control,author="48",editor="1",pages="0",title="0",year="1"}%
  }%
  \if@filesw
    \immediate\write\@auxout{\string\citation{apsrev41Control}}%
  \fi
}
\makeatother

\AtBeginDocument{\setlength{\parindent}{2em}}

\begin{document}
\title{Three-Body Structure and Decay of the \texorpdfstring{$\pi^-dt$}{\unichar{960}\unichar{8315}dt} Molecular Ground State}

\author{Qian-Hui Li}
\affiliation{School of Physics, Nanjing University, Nanjing, Jiangsu 210093, China}

\author{Zhao-Yang Wu}
\affiliation{School of Physics, Nanjing University, Nanjing, Jiangsu 210093, China}

\author{Qian Wu}
~\email[]{qwu@nju.edu.cn}
\affiliation{School of Physics, Nanjing University, Nanjing, Jiangsu 210093, China}

\author{Zhu-Fang Cui}
\email[]{phycui@nju.edu.cn}
\affiliation{School of Physics, Nanjing University, Nanjing, Jiangsu 210093, China}

\begin{abstract}
\setlength{\parindent}{2em}
\revision{We use the nonadiabatic three-body Gaussian Expansion Method to study the intrinsic decay of the $\pi^-dt$ molecular ground state.} This system provides a controlled few-body setting in which $\pi^-$--nucleus absorption and $d$--$t$ fusion can be investigated within a unified framework. The $d$--$t$ optical potentials are constrained by the low-energy fusion $S$ factor. Purely absorptive $\pi d$ and $\pi t$ optical potentials are separately calibrated to the \revision{corresponding} pionic-atom $1s$ widths, and five parameterizations of each interaction sector are examined. \revision{For the representative potentials, the separately calculated molecular $\pi d$ and $\pi t$ absorption widths are 0.6425 and 0.6146~eV, respectively, about 55\% and 60\% of the corresponding atomic $1s$ widths. Pion absorption dominates the decay even with this reduction. The full complex eigenvalue gives a width of 1.2490~eV and a lifetime of $5.27\times10^{-16}$~s. The $d$--$t$ fusion rate is about ten times that in the $dt\mu$ ground state, yet the estimated fusion branching fraction is only $6.51\times10^{-3}$.}
\end{abstract}
\maketitle
\setlength{\parindent}{2em}

\begingroup
\setlength{\parskip}{0pt}
\section{Introduction}
{The pion ($\pi$) is both the lightest hadron and the Goldstone boson. Most of the strongly interacting systems in the Universe and nuclei can be very well described in terms of nucleon ($N$) and $\pi$. Therefore, it is of fundamental importance to understand as quantitatively as possible the complicated but common situation in which a $\pi$ interacts with a nucleus. \revision{At nuclear length scales, $\pi$ exchange plays an important role in the long-range part of the $N$--$N$ interaction~\cite{Epelbaum2009}. The study of pion--nucleus interactions provides valuable information on low-energy strong interactions and nuclear reaction mechanisms~\cite{Lee2002}.} Pionic atoms are particularly valuable because their strong-interaction shifts and widths probe the $\pi$--nucleus interaction at threshold~\cite{meissner2005pionnucleon,FriedmanGal2007}. \revision{In particular, pion absorption is sensitive to the spatial overlap between the pion and the nucleus at short distances~\cite{bertsch1978threshold}. This sensitivity makes pionic atoms useful for constraining the absorptive interactions employed in few-body calculations.}}

{\color{black}Adding a second nucleus to a pionic atom provides a three-body setting in which to test pion--nucleus interactions constrained by atomic data. In molecular ions such as $\pi^-pp$, $\pi^-dd$, and $\pi^-dt$, the pion is attracted to both nuclei, and its short-range overlap with either nucleus depends on the motion of all three particles. Three-body Coulomb calculations show that the ground states of $\pi^-pp$ and $\pi^-dd$ are molecular $S$ states with zero total orbital angular momentum~\cite{Kilic2004}. The $\pi^-dt$ ground state shares this symmetry. Its two distinct nuclei allow us to study pion absorption by the deuteron and the triton in the same molecule. The corresponding atomic $1s$ widths provide natural references for examining how the three-body environment affects each channel.}

\begin{figure*}
\centering
\includegraphics[width=0.98\textwidth]{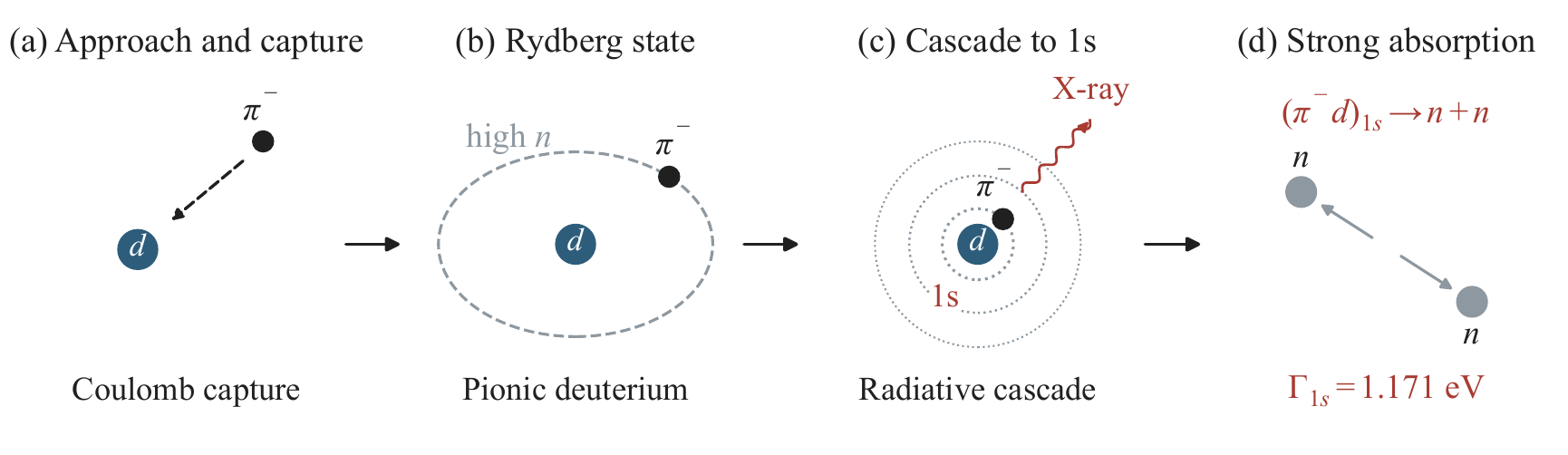}
\caption{Schematic illustration of {$\pi$} capture in deuterium, the atomic cascade toward the $1s$ state, and strong absorption through $(\pi^-d)_{1s}\to n+n$. The atomic $1s$ width constrains the $\pi d$ absorptive optical potential.}
\label{fig:process}
\end{figure*}

{\color{black}Another attractive feature of the $\pi^-dt$ molecule is the possibility of rapid $d$--$t$ fusion in competition with pion absorption. The muonic molecule $dt\mu$, well studied in the context of muon-catalyzed fusion~\cite{Nagamine1998,Froelich1992,Ponomarev1990,Breunlich1989,Wu2026,Kamimura1988}, provides a natural reference. Its calculated ground-state fusion rate is of order $10^{12}$~s$^{-1}$~\cite{KamimuraKino2023,Wu2024prc}. The $\pi^-$ has the same charge as the $\mu^-$ but a larger mass. The resulting shorter Coulomb length scale in $\pi^-dt$ may increase the probability of finding the two nuclei within the range of the nuclear force, enhancing the fusion rate. An important question is therefore whether such an enhancement can lead to an appreciable fusion branching fraction in the presence of strong pion absorption. The fusion reaction can be written schematically as}
\begin{equation}
  (\pi^-dt)_{J=v=0}\to\alpha+n+\pi^-+17.6\,\mathrm{MeV},
  \label{eq:pidt-fusion}
\end{equation}
{where} $J$ and $v$ denote the rotational and vibrational quantum numbers, respectively.
\revision{This process competes with pion absorption by either nucleus. The following reactions illustrate nonradiative pion absorption in the spectator approximation.}
\begin{subequations}
\label{eq:absorption}
\begin{align}
  (\pi^-dt)_{J=v=0}&\to t+n+n,
  \label{eq:pid-absorption}\\
  (\pi^-dt)_{J=v=0}&\to d+n+n+n.
  \label{eq:pit-absorption}
\end{align}
\end{subequations}
\revision{In these reactions, the remaining nucleus is assumed to act as a spectator. The corresponding nonradiative absorption processes in isolated pionic atoms are $(\pi^-d)_{1s}\to n+n$ and $(\pi^-t)_{1s}\to n+n+n$.} After capture into an excited atomic orbit, the {$\pi$} undergoes a cascade toward low-lying states, where its overlap with the nucleus allows strong absorption~\cite{LeonBethe1962,Strauch2011}. {Fig.}~\ref{fig:process} illustrates this sequence for pionic {d}. \revision{The atomic $1s$ widths of pionic deuterium and pionic tritium provide constraints on the corresponding short-range absorptive interactions~\cite{Bistirlich1976,Strauch2010,Strauch2011}. The values adopted in the present calculation are discussed in Sec.~\ref{sssec:piN optical potential}.}

Despite these studies, the existing pionic- and antiprotonic-molecule literature~\cite{Korobov1993,Jonsell1999,Kilic2004,Frolov2013} does not provide a nonadiabatic three-body calculation of the competing decay paths of the $\pi^-dt$ ground state. We use the three-body Gaussian Expansion Method (GEM)~\cite{Hiyama2003GEM} with complex optical potentials to calculate the conditional decay of \revision{the $J=0$, $v=0$ ground state.} \revision{We compare the rates for $d$--$t$ fusion and for pion absorption by each nucleus, and examine how the absorption widths change when the calibrated potentials are applied to the molecule.}

The {rest} of this paper is organized as follows. {Sec.}~{\ref{frame}} presents the theoretical framework, including the three-body Hamiltonian and Jacobi coordinates, the optical-potential calibration and benchmarks, and the {GEM} together with the extraction of decay widths and branching fractions. {Sec.}~{\ref{results}} first presents the bound-state energy levels and the comparison of pionic and muonic fusion rates, then examines {$\pi$} absorption and the competing decay widths, followed by the absorption-range dependence and comparison with pionic-atom data. {Sec.~\ref{summary} is a brief summary.}

\endgroup
\section{Theoretical Framework}\label{frame}

\subsection{Three-body Hamiltonian and Jacobi coordinates}
\begin{figure*}
\centering
\includegraphics[width=0.95\textwidth]{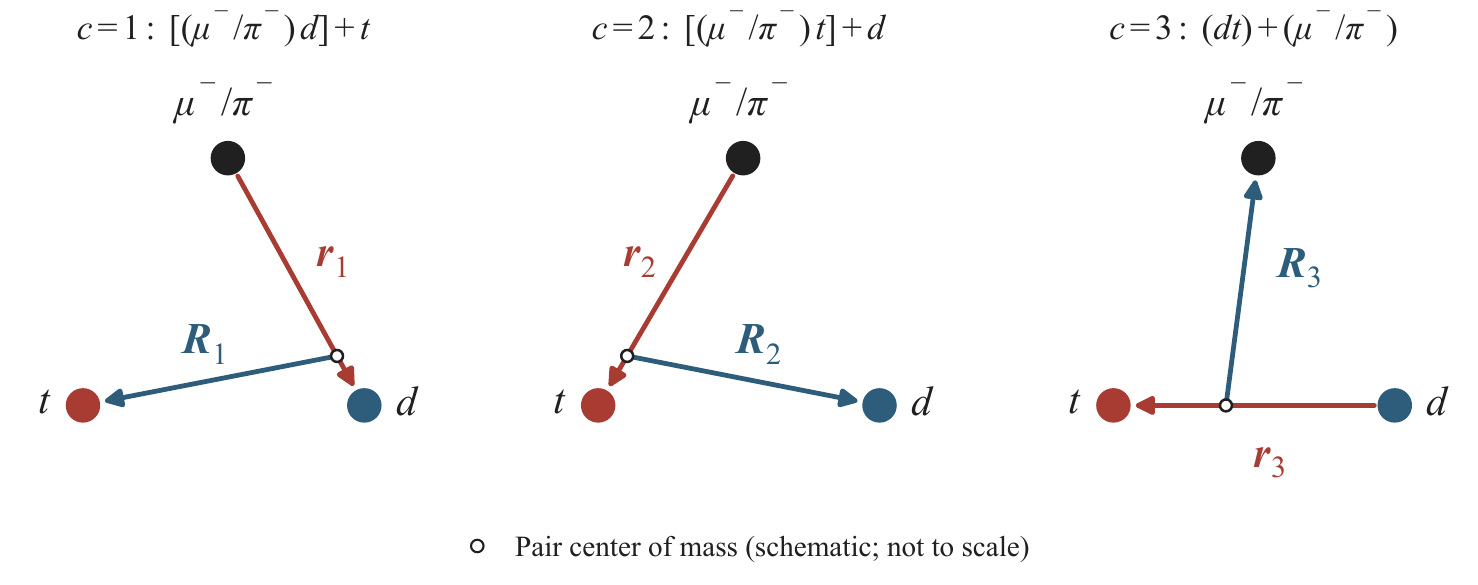}
\caption{\footnotesize Three Jacobi-coordinate sets for the $\mu^-dt$ and $\pi^-dt$ systems. Red arrows denote the pair coordinates $\mathbf r_c$, and blue arrows denote the coordinates $\mathbf R_c$ from each pair center of mass to the spectator. Open circles indicate pair centers of mass; the positions are schematic and not to scale.}
\label{fig:jacobi}
\end{figure*}

We use three Jacobi-coordinate sets for $xdt$ systems ($x=\mu^-$ or $\pi^-$), labeled $c=1,2,3$, as shown in Fig.~\ref{fig:jacobi}:
\begin{itemize}
\item $c=1$: $\mathbf{r}_1$ = {$x$}--$d$ relative coordinate,
  $\mathbf{R}_1$ = $t$--({$x$}+$d$) c.m. coordinate
\item $c=2$: $\mathbf{r}_2$ = {$x$}--$t$ relative coordinate,
  $\mathbf{R}_2$ = $d$--({$x$}+$t$) c.m. coordinate
\item $c=3$: $\mathbf{r}_3$ = $d$--$t$ relative coordinate,
  $\mathbf{R}_3$ = {$x$}--($d$+$t$) c.m. coordinate
\end{itemize}
{For particles $i$ and $j$ of masses $m_i$ and $m_j$, respectively, we denote their reduced mass by $\mu_{ij}=m_i m_j/(m_i+m_j)$.}
{The} three coordinate sets are used together rather than selecting a single
dominant two-body cluster. The first two sets resolve the $\pi d$ and $\pi t$ coordinates relevant to {$\pi$} absorption, while the third treats the $d$--$t$
relative coordinate directly and is especially useful for describing the short-range fusion operator. Their simultaneous inclusion allows the state to rearrange among these cluster configurations in a nonadiabatic calculation.

The nonrelativistic three-body Hamiltonian for the $\mu^-dt$ and $\pi^-dt$ systems is:
\begin{widetext}
    \begin{equation}
\begin{gathered}
  H_{dt\mu}=T_{\mathbf{r}_c}+T_{\mathbf{R}_c}+V^{(C)}(r_1)+V^{(C)}(r_2)
  +V_{dt}^{(N)}(r_3)+iW_{dt}^{(N)}(r_3)+V_{dt}^{(C)}(r_3).\\
  H_{dt\pi}=T_{\mathbf{r}_c}+T_{\mathbf{R}_c}+V_{\pi d}^{(C)}(r_1)+V_{\pi d }^{(N)}(r_1)+iW_{\pi d }^{(N)}(r_1)+V_{\pi t}^{(C)}(r_2)+V_{\pi t}^{(N)}(r_2)+iW_{\pi t}^{(N)}(r_2)\\
+V_{dt}^{(C)}(r_3)+V_{dt}^{(N)}(r_3)+iW_{dt}^{(N)}(r_3).
\end{gathered}
  \label{eq:ham-mudt}
\end{equation}
\end{widetext}

Here $T_{\mathbf{r}_c}$ and $T_{\mathbf{R}_c}$ are the kinetic terms, $V^{(C)}$ denotes the Coulomb interactions (for example, $V_{\pi d}^{(C)}=-Z_\pi Z_d e^2/r_1$). The terms $V_{dt}^{(N)}$ and $W_{dt}^{(N)}$ are the real and imaginary parts, respectively, of the $d$--$t$ nuclear optical potential. For $\pi^-dt$, the Hamiltonian also includes the terms $V_{\pi d}^{(N)}$, $W_{\pi d}^{(N)}$, $V_{\pi t}^{(N)}$, and $W_{\pi t}^{(N)}$, which describe the strong {$\pi$}--nucleus interactions. \revision{The real Coulomb and nuclear interactions primarily determine the molecular binding and spatial structure. The negative imaginary terms account for the loss of probability through $d$--$t$ fusion and pion absorption.}
\revision{In the full calculation, all three absorptive potentials are included simultaneously, and the total decay width is extracted from the complex eigenenergy. The individual decay channels are investigated through separate calculations, as described in Sec.~\ref{ssec:gem}.} Physical constants used in this work are listed in Table ~\ref{constants}.

\begin{table}
\centering
\caption{Physical constants used in the calculation.}
\resizebox{0.98\columnwidth}{!}{%
\begin{tabular}{lll}
\hline
Quantity & Symbol & Value \\
\hline
{$\pi$} mass & $m_\pi$ & 139.57 MeV/$c^2$ \\
{$\mu^-$} mass  & $m_\mu$ & 105.66 MeV/$c^2$ \\
{$\pi$} Bohr radius & $a_\pi = \hbar c/(m_\pi c^2\alpha)$ & 193.7 fm \\
{$\pi$} Rydberg & $E_{R,\pi} = \frac{1}{2}m_\pi c^2\alpha^2$ & 3716 eV \\
$\hbar c$ & -- & 197.327 MeV$\cdot$fm \\
$\hbar$ & -- & $6.582\times10^{-16}$ eV$\cdot$s \\
\hline
\end{tabular}%
}\label{constants}
\end{table}

\subsection{\texorpdfstring{$d$--$t$}{d--t} optical potential}
\label{sssec:dt optical potential}
We describe the $d$--$t$ interaction with a Woods--Saxon optical potential, a standard choice for nucleus--nucleus interactions.
\begin{equation}
  \begin{split}
    V_{dt}(r) &= \frac{V_0}{1+\exp[(r-R)/a]}\\
    &\quad{}+i\,\frac{W_0}{1+\exp[(r-R_I)/a_I]},
  \end{split}
  \label{eq:dt woodssaxon}
\end{equation}
where the real part $V_0$ describes the mean nuclear interaction and the
imaginary part $W_0$ encodes the inelastic channels. The Coulomb interaction between $\mu^-/\pi^-$ and the nucleus is treated separately and exactly in Eq.~\eqref{eq:ham-mudt}.
The $d$--$t$ potential parameters are determined by reproducing the reaction cross section, and astrophysical $S$-factor {that is defined as}
\begin{equation}
  S(E) = \sigma(E)\,E\,\exp(2\pi\eta),
  \label{eq:sfactor}
\end{equation}
where $\sigma(E)$ is the reaction cross section and $\eta$ is the Sommerfeld parameter for the Coulomb barrier~\cite{bosch1992improved}. The factor $\exp(2\pi\eta)$ removes the
dominant Coulomb-penetration dependence, leaving a
smoother function that reflects the nuclear interaction. 

\begin{figure}
\centering
\includegraphics[width=0.49\textwidth]{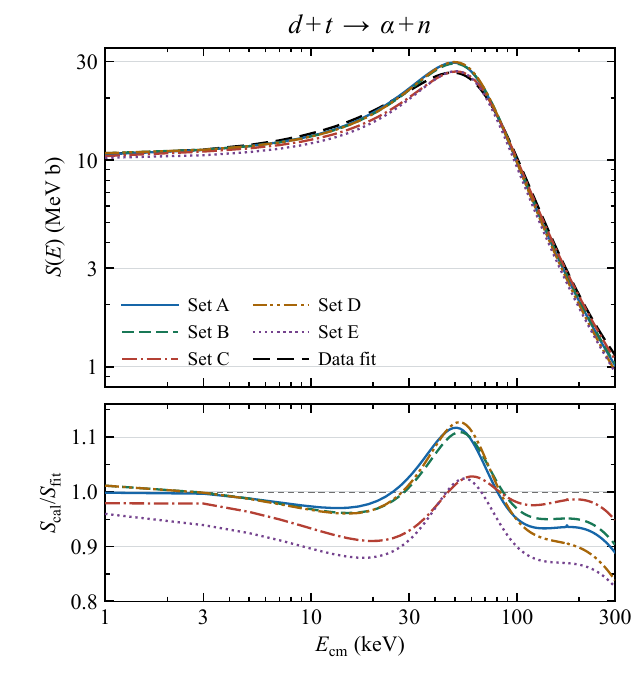}
\caption{\footnotesize {Astrophysical $S$ factor for $d+t\to\alpha+n$. The upper panel compares the five optical-potential calculations~\cite{Wu2024prc} using the parameters in Table~\ref{tab:dt_5sets} with a fit to the experimental data~\cite{Serpico2004} (black dashed curve). Distinct line styles identify the five sets. The lower panel shows the ratio $S_{\rm cal}/S_{\rm fit}$ at the same energies. Both panels span 1--300~keV, with calculated values sampled every 2~keV starting at 1~keV.}}
\label{fig:sfactor}
\end{figure}

{For} the low-energy $d+t\to\alpha+n$ reaction, the only open nuclear exit channel is $\alpha+n$. The reaction cross section is therefore given by the absorption cross section,
\begin{align}
  \sigma_{dt\to\alpha n}(E)
  =&\frac{2I+1}{(2I_d+1)(2I_t+1)}\,\frac{\pi}{k^2}\nonumber\\
    &\times\left(1-\left|S_J(E)\right|^{2}\right),
  \label{eq:sig-dtan}
\end{align}
with the $S$-matrix $S_J(E)${, $I_d=1$,
$I_t=1/2$, and $k=\sqrt{2\mu_{dt}E}/\hbar$}. 
The five $d$--$t$ potential sets (set~A--set~E) listed in Table~\ref{tab:dt_5sets} {are compared with the fit to the experimental $S(E)$ in Fig.~\ref{fig:sfactor}. The largest deviation among the sampled energies is 17.4\%, for set~E near the upper limit of 300~keV.} This agreement supports their use as alternative descriptions of the low-energy $d$--$t$ interaction. We retain all five sets for the molecular calculation and adopt set~B as the reference.

\begin{table}
\centering
\renewcommand{\arraystretch}{1.16}
\setlength{\extrarowheight}{0.6pt}
\setlength{\tabcolsep}{7pt}
\caption{Five $d$--$t$ nuclear potential parameterizations used for the
$S$-factor benchmark. All use a Woods--Saxon form with $a_I=a$.}
\par\vspace{2pt}
\begin{tabular}{lccccc}
\hline
Set & \shortstack{$V_0$\\(MeV)} & \shortstack{$R$\\(fm)} & \shortstack{$a$\\(fm)} &
\shortstack{$W_0$\\(MeV)} & \shortstack{$R_I$\\(fm)} \\
\hline
A & $-58.52$ & 2.5 & 0.3 & $-0.30$ & 2.5 \\
B & $-38.01$ & 3.0 & 0.5 & $-0.30$ & 3.0 \\
C & $-28.27$ & 3.0 & 1.0 & $-0.66$ & 2.0 \\
D & $-16.04$ & 5.0 & 0.3 & $-0.22$ & 2.5 \\
E & $-13.19$ & 5.0 & 1.0 & $-0.33$ & 3.0 \\
\hline
\end{tabular}
\label{tab:dt_5sets}
\end{table}

\subsection{\texorpdfstring{$\pi d$ and $\pi t$}{\unichar{960}d and \unichar{960}t} absorptive optical potentials}
\label{sssec:piN optical potential}
We describe strong {$\pi$} absorption by the {d} and {t} using purely imaginary Woods--Saxon nuclear optical potentials:
\begin{equation}
  U_{\pi N}^{(N)}(r)=iW_{\pi N}^{(N)}(r)
  =i\,\frac{W_{0,N}}{1+\exp[(r-R_I)/a_I]}.
  \label{eq:piN woodssaxon}
\end{equation}
\revision{Here $N=d,t$, and $W_{0,N}<0$. Each imaginary potential represents the inclusive loss associated with pion capture by the corresponding nucleus. The potentials are calibrated to the total atomic $1s$ widths, which include contributions from both nonradiative absorption and radiative capture. Individual final states are not resolved in the present optical-potential treatment.}

In this absorptive {treatment}, we set $V_{\pi d}^{(N)}=V_{\pi t}^{(N)}=0$ in both the two-body atomic calibration and the three-body molecular calculation. This choice provides a common description of the absorption operators calibrated to atomic decay widths. It neglects the real strong-interaction contribution and does not aim to reproduce the measured atomic strong-interaction energy shifts~\cite{Strauch2010,Strauch2011}. The effect of the omitted real interaction is a model uncertainty that would require a separate analysis constrained by atomic shifts as well as widths. The $d$--$t$ nuclear optical potential, including its real part, is retained when describing fusion.

The $\pi d$ and $\pi t$ absorptive strengths are calibrated independently in separate two-body calculations, without the $d$--$t$ interaction. We consider five paired parameter sets, labeled set~$\pi\mathrm{A}$ through set~$\pi\mathrm{E}$. Within each set, the two absorption potentials have the same radius $R_I$ and diffuseness $a_I$. The common radii are 1.2, 1.5, 1.6, 1.8, and 2.0~fm, respectively, while $a_I=0.5$~fm is fixed for all sets. For each radius, $W_{0,d}$ and $W_{0,t}$ are adjusted separately to reproduce \revision{the adopted central values of the corresponding atomic $1s$ widths}. These variations test the dependence on the range of the absorption operators after calibration to the same atomic data.

Experimental information on the {$\pi$}--deuteron interaction also comes from measurements of $\pi^+d\to pp$ absorption~{\cite{Ritchie1991prl}} and near-threshold $pp\to d\pi^+$ production~{\cite{Drochner1996}}. At threshold, the {$\pi$-production} strength is related to $\pi^-d\to nn$ absorption through detailed balance and charge symmetry, with Coulomb effects treated appropriately~\cite{Strauch2010,Strauch2011}. \revision{For pionic deuterium, the $1s$ width was determined from high-resolution X-ray spectroscopy, yielding $\Gamma_{1s}(\pi d)=1.171^{+0.023}_{-0.049}$~eV~\cite{Strauch2010,Strauch2011}. For pionic tritium, Bistirlich et al.~\cite{Bistirlich1976} measured a radiative capture branching fraction of $(4.5\pm0.8)\%$. By combining this measurement with a theoretically calculated radiative capture width, they inferred a total $1s$ width of $\Gamma_{1s}(\pi t)=1.02\pm0.18$~eV. The central values of these two atomic widths are adopted as the calibration targets for the corresponding absorptive potentials. The uncertainties in these inputs, particularly for pionic tritium, have not been propagated to the molecular decay widths in the present calculation.}

The short-range absorption operators are represented phenomenologically by the imaginary optical potentials~{\cite{LeonBethe1962,EricsonEricson1966,bertsch1978threshold}}. For a specified radial shape, the atomic width constrains its absorption-weighted integral, while different radial shapes can reproduce the same atomic width with different depths. The calibrated operators are subsequently used in the three-body Hamiltonian. The extraction of individual molecular widths by activating one absorptive term at a time is described in Sec.~\ref{ssec:gem}.

The calibration proceeds by multiplicative rescaling:
\begin{equation}
  W_0^{\rm new}=W_0^{\rm old}\,
  \frac{\Gamma_{\rm target}}{\Gamma_{\rm calc}},
  \label{eq:rescale}
\end{equation}
iterated until the calculated atomic width agrees with the target. For $W_{\pi N}^{(N)}(r)=W_{0,N}f_N(r)$, the first-order estimate is
\begin{equation}
  \Gamma_N\simeq-2W_{0,N}\int
  |\Psi_{1s}^{(C)}(\mathbf r)|^2 f_N(r)\,d^3r,
  \label{eq:atomic-width-linear}
\end{equation}
where $\Psi_{1s}^{(C)}$ is the normalized Coulombic atomic wave function. The width is therefore approximately proportional to $|W_{0,N}|$ when the wave function changes weakly under absorption. In the complex-eigenvalue calculation, the normalized wave function depends on the absorptive potential, and
\begin{equation}
  \Gamma(W)=-2\int |\Psi(W;\mathbf r)|^2\,W(r)\,d^3r.
  \label{eq:atomic-width-complex}
\end{equation}
Its response to $W$ produces higher-order corrections to the linear estimate.

\revision{For a point Coulomb interaction, the normalized nonrelativistic $\pi d$ wave function in the $1s$ state is}
\begin{equation}
  \Psi_{1s}(r)=\frac{1}{\sqrt{\pi a_{\pi d}^3}}\,
  \mathrm e^{-r/a_{\pi d}}.
  \label{eq:atomic-1s-estimate}
\end{equation}
\revision{Here $a_{\pi d}=\hbar/(\alpha\mu_{\pi d}c)\simeq208.16$~fm, with $\mu_{\pi d}$ the reduced mass. For a nuclear radius $R_N=1.5$~fm, the probability inside this radius is}
\begin{equation}
  \begin{split}
    P_{\rm nuc}&=\int_{r<R_N}|\Psi(r)|^2\,d^3r\\
    &\simeq\frac{4}{3}\left(\frac{R_N}{a_{\pi d}}\right)^3
    \revision{\simeq5\times10^{-7}}.
  \end{split}
\end{equation}
\revision{The Woods--Saxon potential extends beyond $R_N$. We evaluate Eq.~\eqref{eq:atomic-width-complex} over all radii and verify that the result agrees with $-2\operatorname{Im}E_{1s}$.}

\revision{All five sets in Table~\ref{tab:piN_5sets} reproduce the atomic widths of 1.171~eV for $\pi d$ and 1.020~eV for $\pi t$ to the precision shown. We then use the same potentials in the molecule.}

\begin{table}[!htbp]
\centering
\renewcommand{\arraystretch}{1.16}
\setlength{\extrarowheight}{0.6pt}
\setlength{\tabcolsep}{7pt}
\caption{Five paired $\pi d$ and $\pi t$ absorptive Woods--Saxon potential sets. Within each set, the two channels share the same radius $R_I$ and diffuseness $a_I=0.5$~fm. \revision{The two depths are fitted separately to the atomic $1s$ widths at each $R_I$.} The real nuclear parts of both {$\pi$}--nucleus potentials are set to zero.}
\label{tab:piN_5sets}
{\small
\par\vspace{2pt}
\begin{tabular}{lrrr}
\hline
Set & \shortstack{$R_I$\\(fm)}
& \shortstack{$W_{0,d}$\\(MeV)}
& \shortstack{$W_{0,t}$\\(MeV)} \\
\hline
$\pi\mathrm{A}$ & 1.2 & $-0.84788$ & $-0.68901$ \\
$\pi\mathrm{B}$ & 1.5 & $-0.56759$ & $-0.46125$ \\
$\pi\mathrm{C}$ & 1.6 & $-0.50025$ & $-0.40653$ \\
$\pi\mathrm{D}$ & 1.8 & $-0.39274$ & $-0.31917$ \\
$\pi\mathrm{E}$ & 2.0 & $-0.31251$ & $-0.25398$ \\
\hline
\end{tabular}
}
\end{table}

\subsection{Gaussian Expansion Method}
\label{ssec:gem}
\label{ssec:widths-branching}
The two- and three-body Schr\"{o}dinger equations can be solved using the GEM, a variational approach that has been extensively developed~\cite{Hiyama2003GEM}. The advantages of the GEM basis are discussed in detail in Sec.~III A of Ref.~\cite{KamimuraKino2023}. In the GEM, the radial wave functions of the three rearrangement channels are expanded in a set of basis functions consisting of properly chosen Gaussian functions with optimized range parameters and angular momenta. This basis set has been shown to provide an accurate and efficient description of both short-range nuclear correlations and long-range Coulomb asymptotics, and has been successfully employed for a broad class of few-body systems, including muonic molecules, hypernuclei, and antiprotonic atoms~\cite{Hiyama2003GEM}.
For the $\pi^-dt$ three-body calculation, the wave function is expanded in GEM basis functions in all three
Jacobi coordinate sets:
\begin{equation}
  \Psi_{JM} = \sum_{c=1}^{3}\sum_{nl,NL}
    A_{nl,NL}^{(c)}\,
    \phi_{nl}^{(c)}(\mathbf{r}_c)\,\psi_{NL}^{(c)}(\mathbf{R}_c),
  \label{eq:gem}
\end{equation}
with
\begin{align}
  \phi_{nlm}(\mathbf{r}) &= N_{nl}\,r^{l}\,e^{-\nu_n r^2}\,Y_{lm}(\hat{\mathbf{r}}),\\
  \psi_{NLM}(\mathbf{R}) &= N_{NL}\,R^{L}\,e^{-\lambda_N R^2}\,Y_{LM}(\hat{\mathbf{R}}).
\end{align}

The nonlinear parameters $\nu_n$ and $\lambda_N$ are chosen in geometric
progression to cover both short- and long-range behavior, following the
standard GEM prescription~\cite{Wu2024prc,Kamimura1988}.

For a fixed total angular momentum, the angular momenta associated with
$\mathbf r_c$ and $\mathbf R_c$ are coupled to $J$.
{For $J=0$ we include both $(l_c,L_c)=(0,0)$ and $(1,1)$ in each Jacobi set. In channel $c=3$, an additional $(0,0)$ grid with Gaussian ranges from $0.001$ to $0.05\,a_\pi$ (about $0.194$ to $9.69$~fm) resolves the $d$--$t$ relative motion at nuclear distances.} Expanding all three rearrangement channels is important here:
the wave function can develop different short-range correlations in the
$\pi d$, $\pi t$, and $dt$ coordinates, which are sampled by different
absorptive operators.
To benchmark the fusion calculation, we diagonalize the $dt\mu$ three-body Hamiltonian, including the Coulomb interactions and the complex $d$--$t$ nuclear potential. \revision{The muon-catalyzed $d$--$t$ fusion reaction can be represented schematically as}
\begin{equation}
  (dt\mu)_{J=v=0}\to \alpha+n+\mu^-+17.6\,\mathrm{MeV}.
  \label{eq:mudt-fusion}
\end{equation}
The nonadiabatic ground-state wave function, $\Phi_{J=v=0}(dt\mu)$, is obtained using the GEM for few-body systems~\cite{Kamimura1988} and satisfies:
\begin{equation}
  (H_{dt\mu}-E_{00})\,\Phi_{J=v=0}(dt\mu)=0,
  \label{eq:gem-eq}
\end{equation}
$\Phi_{J=v=0}(dt\mu)$ is constructed as the sum of amplitudes of the three
rearrangement channels $c=1$, $2$, and $3$ (see Fig.~\ref{fig:jacobi}):
\begin{align}
  &\Phi_{J=v=0}(dt\mu)=\Phi_0^{(1)}(\mathbf{r}_1,\mathbf{R}_1)\nonumber\\
  &\quad{}+\Phi_0^{(2)}(\mathbf{r}_2,\mathbf{R}_2)
  +\Phi_0^{(3)}(\mathbf{r}_3,\mathbf{R}_3),
  \label{eq:gem-3ch}
\end{align}
where the amplitude of each channel $c$ is expanded in terms of Gaussian
basis functions of the Jacobi coordinates $\mathbf{r}_c$ and $\mathbf{R}_c$:
\begin{align}
  &\Phi_0^{(c)}(\mathbf{r}_c,\mathbf{R}_c)=\sum_{n_s l_c,\,N_c L_c}
  A_{n_c l_c,N_c L_s}^{(c)}\nonumber\\
  &\qquad{}\times\big[\phi_{n_c l_c}(\mathbf{r}_c)\,\psi_{N_c L_c}(\mathbf{R}_c)\big]_{00},
  \label{eq:gem-exp}
\end{align}
with $c=1$--$3$ and
\begin{equation}
  \begin{split}
    \phi_{nlm}(\mathbf{r})&=\phi_{nl}(r)\,Y_{lm}(\hat{\mathbf{r}}),\\
    \phi_{nl}(r)&=N_{nl}\,r^{l}\,e^{-\nu_n r^2},\;(1{\le}n{\le}n_{\max}),\\
    \psi_{NLM}(\mathbf{R})&=\psi_{NL}(R)\,Y_{LM}(\hat{\mathbf{R}}),\\
    \psi_{NL}(R)&=N_{NL}\,R^{L}\,e^{-\lambda_N R^2},\;(1{\le}N{\le}N_{\max}),
  \end{split}
  \label{eq:gem-basis}
\end{equation}
where $N_{nl}$ and $N_{NL}$ are the normalization constants. The Gaussian range
parameters $\nu_n$ and $\lambda_N$ are chosen in a geometric progression:
\begin{equation}
\begin{split}
  \nu_n&=\frac{1}{r_n^2},\qquad r_n=r_1\,a^{n-1},\\
   \lambda_N&=\frac{1}{R_N^2},\qquad R_N=R_1\,A^{N-1}.
  \label{eq:gem-geo}
  \end{split}
\end{equation}
\begin{table*}
\centering
\renewcommand{\arraystretch}{1.16}
\setlength{\extrarowheight}{0.6pt}
\setlength{\tabcolsep}{6.5pt}
\caption{Gaussian basis parameters used in the {$J=0$} three-body $\pi dt$ calculation. All lengths are in units of the {$\pi$}
Bohr radius $a_\pi=\hbar/(m_\pi c\alpha)=193.7$~fm. {Rows 1--3 give the main $(l_c,L_c)=(0,0)$ grids, and row 4 supplements the $d$--$t$ coordinate in channel 3. Rows 5--7 give one $(1,1)$ grid per channel. Counting $n_{\max}N_{\max}$ Gaussian products per row gives $4\times(25\times15)+3\times(10\times10)=1800$ basis functions.}}
\small
\par\vspace{2pt}
\begin{tabular}{ccccccccc}
\hline
$c$ & $l_c$ & $L_c$ & $n_{\max}$ & $r_1$ & $r_{n_{\max}}$
& $N_{\max}$ & $R_1$ & $R_{N_{\max}}$ \\
\hline
1 & 0 & 0 & 25 & 0.100 & 10.0 & 15 & 0.050 & 10.0 \\
2 & 0 & 0 & 25 & 0.100 & 10.0 & 15 & 0.050 & 10.0 \\
3 & 0 & 0 & 25 & 0.100 & 10.0 & 15 & 0.050 & 10.0 \\
3 & 0 & 0 & 25 & 0.001 & 0.05 & 15 & 0.050 & 10.0 \\
1 & 1 & 1 & 10 & 0.100 & 5.0 & 10 & 0.200 & 7.0 \\
2 & 1 & 1 & 10 & 0.100 & 5.0 & 10 & 0.200 & 7.0 \\
3 & 1 & 1 & 10 & 0.100 & 5.0 & 10 & 0.200 & 5.0 \\
\hline
\end{tabular}
\label{tab:basis}
\end{table*}

The eigenenergies and wave functions are obtained using the Rayleigh--Ritz variational method with the Gaussian basis in Table~\ref{tab:basis}. The molecular binding energy relative to the lowest dissociation threshold is defined as $E_b=E_{\rm th}-\operatorname{Re}E$. For $dt\mu$, $E_{\rm th}=-2710.32$~eV is the $(t\mu)_{1s}+d$ threshold energy.

The absorptive optical potentials make the Hamiltonian non-Hermitian, so its eigenenergies are complex:
\begin{equation}
  H\,\Psi = E\,\Psi,
  \qquad E = E_R - i\,\frac{\Gamma}{2},
  \label{eq:eigenvalue}
\end{equation}
where $E_R$ is the real energy relative to the complete-dissociation threshold and $\Gamma=-2\operatorname{Im}E$ is the optical decay width of the metastable state. The corresponding decay rate is
\begin{equation}
  \lambda = \frac{\Gamma}{\hbar}.
  \label{eq:lambda}
\end{equation}
For $dt\mu$, the only absorptive term is the imaginary part of the $d$--$t$ nuclear potential, so the imaginary eigenenergy gives the fusion rate directly, $\lambda_f^{(0)}=-2\operatorname{Im}E_{00}/\hbar$.

The $\pi^-dt$ ground state has three competing decay pathways: $d$--$t$ fusion, $\pi d$ absorption, and $\pi t$ absorption. With all three absorptive potentials present, the imaginary eigenenergy yields the full width $\Gamma_{\rm tot}$ and total rate $\lambda_{\rm tot}=\Gamma_{\rm tot}/\hbar$. To isolate each pathway, we retain all real interactions, activate only the corresponding imaginary potential, and rediagonalize the Hamiltonian. The resulting channel-isolated widths are denoted by $\Gamma_{\rm fus}$, $\Gamma_{\pi d}$, and $\Gamma_{\pi t}$, with rates $\lambda_i=\Gamma_i/\hbar$. The fusion contribution arises from the imaginary part of the $d$--$t$ nuclear potential, while the two {$\pi$-absorption} contributions arise from the imaginary parts of the $\pi d$ and $\pi t$ optical potentials.

\section{Results and Discussion}\label{results}

\subsection{Bound-state energy levels and fusion rates}\label{ssec:levels-fusion}

\begin{figure*}
\centering
\includegraphics[width=0.95\textwidth]{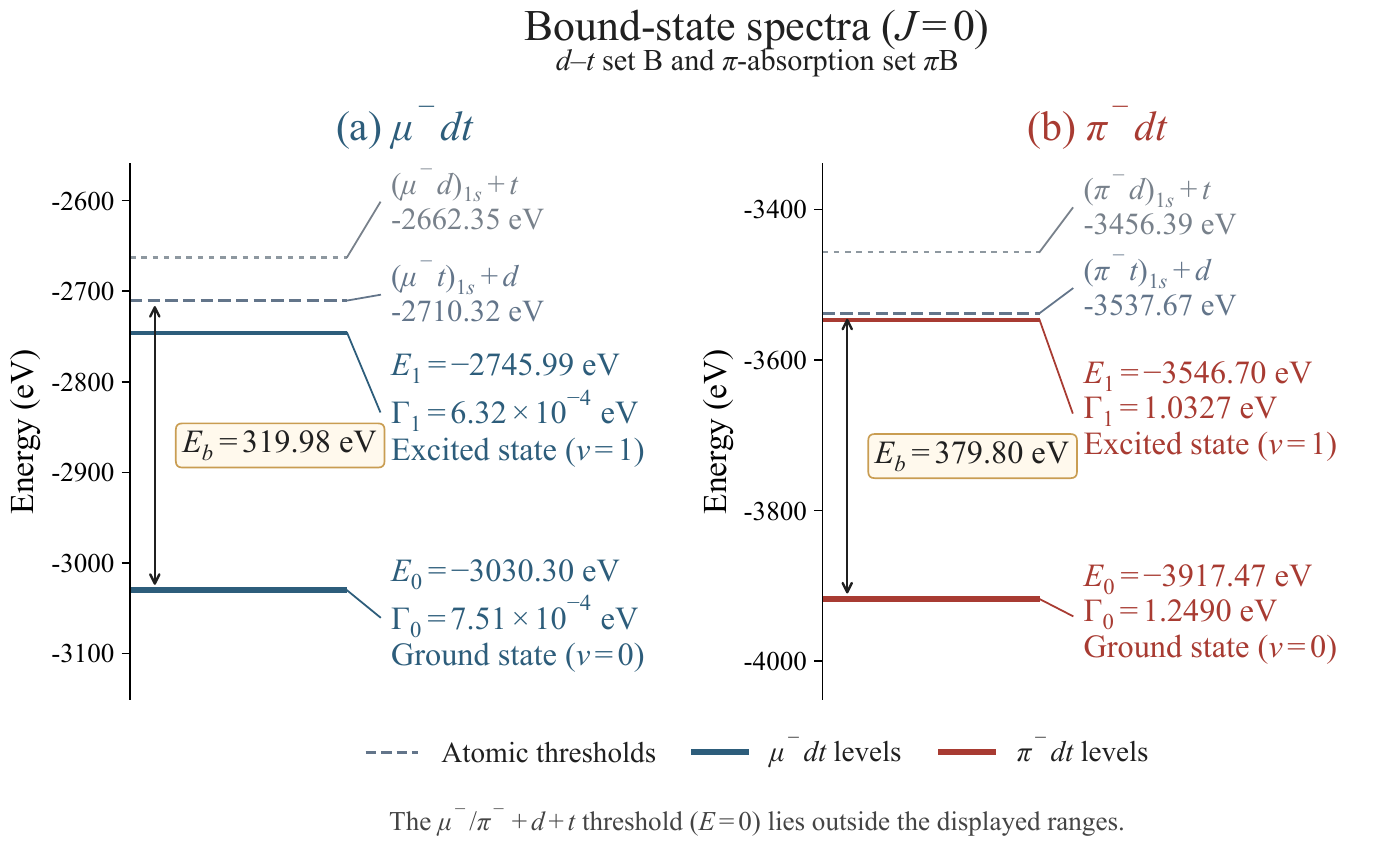}
\caption{\footnotesize Energy-level diagrams for the $J=0$ states of $\mu^-dt$ (left) and $\pi^-dt$ (right), calculated with the GEM using $d$--$t$ set~B and, for the pionic system, absorptive {$\pi$-potential} set~$\pi\mathrm{B}$. \revision{The pionic widths are 1.2490~eV for $v=0$ and 1.0327~eV for $v=1$.} Solid lines indicate the bound-state energies, annotated with their optical widths $\Gamma=-2\operatorname{Im}E$; dashed lines mark the atomic dissociation thresholds. The ground and first excited states correspond to $v=0$ and $v=1$, respectively. The ground-state binding energy $E_b$ is measured from the lowest dissociation threshold. All energies are relative to the three-body breakup threshold $E=0$, which lies outside the displayed ranges.}
\label{fig:level}
\end{figure*}

{Fig.}~\ref{fig:level} summarizes the $J=0$ spectra of $\mu^-dt$ and $\pi^-dt$ obtained by diagonalizing the Hamiltonians in Eq.~\eqref{eq:ham-mudt} with the GEM. The calculations use $d$--$t$ set~B and, for the pionic system, the absorptive {$\pi$-potential} set~$\pi\mathrm{B}$ of Table~\ref{tab:piN_5sets}, with the real {$\pi$}--nucleus nuclear potentials set to zero.
\revision{For the $\pi^-dt$ ground state we obtain}
\begin{equation}
  \revision{E_0=(-3917.47096688-i\,0.62450949)~\mathrm{eV}.}
  \label{eq:e17}
\end{equation}
\revision{We measure the real part of $E_0$ from the $\pi^-+d+t$ breakup threshold. The lowest atomic threshold shown in Fig.~\ref{fig:level} is $(\pi^-t)_{1s}+d$ at $-3537.67$~eV, giving $E_b=379.80$~eV. The optical width $\Gamma_0=-2\operatorname{Im}E_0$ is 1.2490~eV. For the first vibrational excitation we find $\operatorname{Re}E_1=-3546.70$~eV and $\Gamma_1=1.0327$~eV.}

\revision{In the present three-body calculations, we obtain two $J=0$ levels below the lowest atomic dissociation threshold in each system, corresponding to the ground state ($v=0$) and the first vibrationally excited state ($v=1$). In both systems, the first excited state lies considerably closer to the lowest dissociation threshold than the ground state.}

The three-body GEM calculations give the ground- and excited-state energies of both molecular systems. The dissociation thresholds are calculated separately with the two-body GEM and are consistent with the results reported in Ref.~\cite{Kilic2004}. \revision{Replacing $\mu^-$ with $\pi^-$ increases the ground-state binding energy relative to the lowest dissociation threshold from $E_b=319.98$~eV in $\mu^-dt$ to $E_b=379.80$~eV in $\pi^-dt$. This stronger binding is consistent with the larger pion mass ($m_{\pi^-}\simeq273\,m_e$ compared with $m_{\mu^-}\simeq207\,m_e$) and the correspondingly smaller Coulombic length scale. This difference in mass also motivates a comparison of the spatial distributions of the $d$--$t$ pair in the two molecular systems.}

\begin{figure}[!htbp]
\centering
\includegraphics[width=0.49\textwidth]{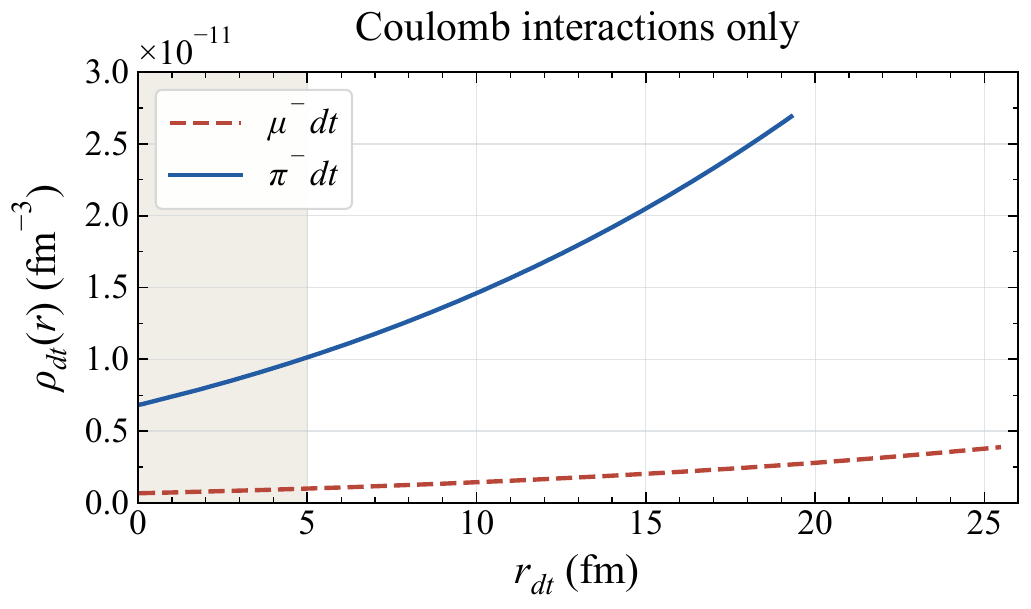}
\caption{\footnotesize Angle-integrated $d$--$t$ pair densities $\rho_{dt}(r_3)$, defined in Eq.~\eqref{eq:dt-pair-density}, for the pure-Coulomb ground states of $\mu^-dt$ (red dashed curve) and $\pi^-dt$ (blue solid curve). The shaded region, $r_{dt}<5$~fm, indicates the nuclear-interaction scale and highlights the larger short-range pair density in the pionic molecule.}
\label{fig:density}
\end{figure}

To isolate the effect of the light-particle mass on the nuclear configuration relevant to fusion, we compare the $d$--$t$ pair densities of the $\mu^-dt$ and $\pi^-dt$ ground states with only the three Coulomb interactions included. For either system, let $\Phi_{J=v=0}$ denote the normalized three-body ground-state wave function, as in Eq.~\eqref{eq:gem-eq}. In the third Jacobi-coordinate set, the angle-integrated pair density is defined as
\begin{equation}
  \rho_{dt}(r_3)=\int d\Omega_{\mathbf r_3}\int_{\mathbb R^3}d^3R_3\,
  \left|\Phi_{J=v=0}(\mathbf{r}_3,\mathbf{R}_3)\right|^2.
  \label{eq:dt-pair-density}
\end{equation}
The integration covers the entire $\mathbf R_3$ space and the solid angle of $\mathbf r_3$, leaving only the nuclear separation $r_3$. Thus, $\int_0^\infty r_3^2\rho_{dt}(r_3)\,dr_3=1$, and $r_3^2\rho_{dt}(r_3)\,dr_3$ is the probability of finding the two nuclei at separations between $r_3$ and $r_3+dr_3$. The density $\rho_{dt}(r_3)$ has units of fm$^{-3}$; the angular integration is already included, so no additional factor of $4\pi$ enters this normalization. {Fig.}~\ref{fig:density} shows $\rho_{dt}(r_3)$ itself, without the radial weight $r_3^2$.

Within the nuclear-interaction region highlighted in Fig.~\ref{fig:density}, the pure-Coulomb $\pi^-dt$ pair density is approximately one order of magnitude larger than that of $\mu^-dt$. Since the particle charges are identical in the two calculations, this enhancement reflects the larger {$\pi$} mass and the associated reduction in the Coulombic length scale. This larger short-range probability density suggests a substantially enhanced fusion rate in the pionic molecule. The expectation is qualitative, since the fusion width depends on the overlap with the absorptive nuclear potential in the interacting molecular state.

To test this expectation, we calculate the ground-state fusion rates of both systems using the same five $d$--$t$ optical potentials, set~A through set~E, from Table~\ref{tab:dt_5sets}. The calculations retain all Coulomb interactions and the complex $d$--$t$ nuclear potential; the {$\pi$}--nucleus nuclear potentials are switched off when isolating fusion in $\pi^-dt$. Table~\ref{tab:fus_dep} compares the resulting pionic and muonic fusion rates and lists the pionic fusion widths.

\begin{table}[!htbp]
\centering
\renewcommand{\arraystretch}{1.16}
\setlength{\extrarowheight}{0.6pt}
\setlength{\tabcolsep}{3pt}
\caption{Comparison of ground-state fusion rates in $\pi^-dt$ and $\mu^-dt$ for the same five $d$--$t$ optical potentials, set~A through set~E. All Coulomb interactions are retained, while the {$\pi$}--nucleus nuclear potentials are switched off in the pionic calculation. The fusion widths refer to $\pi^-dt$. The final column gives the pionic-to-muonic fusion-rate ratio.}
\label{tab:fus_dep}
{\small
\par\vspace{2pt}
\begin{tabular}{lrrrr}
\hline
\shortstack{$d$--$t$\\set}
& \shortstack{$\Gamma_{\rm fus}(\pi dt)$\\(eV)}
& \shortstack{$\lambda_{\rm fus}(\pi dt)$\\($10^{12}$ s$^{-1}$)}
& \shortstack{$\lambda_{\rm fus}(\mu dt)$\\($10^{12}$ s$^{-1}$)}
& \shortstack{$\lambda_{\rm fus}(\pi dt)$\\$/\lambda_{\rm fus}(\mu dt)$} \\
\hline
A & 0.00814 & 12.37 & 1.14 & 10.85 \\
B & 0.00812 & 12.34 & 1.14 & 10.82 \\
C & 0.00784 & 11.91 & 1.12 & 10.63 \\
D & 0.00752 & 11.43 & 1.11 & 10.30 \\
E & 0.00812 & 12.34 & 1.07 & 11.53 \\
\hline
\end{tabular}
}
\end{table}

The calculated $\mu^-dt$ fusion rates lie between $1.07\times10^{12}$ and $1.14\times10^{12}$~s$^{-1}$, consistent with the established ground-state scale of approximately $10^{12}$~s$^{-1}$~\cite{Wu2024prc,KamimuraKino2023}. This comparison provides a molecular-level consistency check complementary to the two-body $S$-factor test. For $\pi^-dt$, the fusion widths range from 0.00752 to 0.00814~eV, corresponding to rates of approximately $(1.14\text{--}1.24)\times10^{13}$~s$^{-1}$. For each matched potential set, the pionic fusion rate is about 10.3--11.5 times the muonic rate. Thus, the direct rate calculation confirms the substantial enhancement anticipated from the pure-Coulomb pair-density comparison. The approximately 8.2\% maximum-to-minimum variation of the pionic fusion widths characterizes the dependence on the tested $d$--$t$ parameterizations; competition with {$\pi$} absorption is examined next.

\subsection{\texorpdfstring{$\pi$}{\unichar{960}} absorption}
\label{ssec:channel decomposition and}

\revision{Table~\ref{tab:decay rates and branching ratio} compares pion absorption with fusion in the $\pi^-dt$ ground state. For $d$--$t$ set~B and pion set~$\pi\mathrm{B}$, the isolated $\pi d$ and $\pi t$ absorption rates are $9.762\times10^{14}$ and $9.338\times10^{14}$~s$^{-1}$, respectively. Each exceeds the isolated fusion rate of $1.236\times10^{13}$~s$^{-1}$ by a factor of about 80.}

\revision{The two isolated absorption channels give a combined width of 1.2571~eV and a rate of $1.910\times10^{15}$~s$^{-1}$. Including the isolated fusion channel in the sum and comparing with the full calculation gives}
\begin{equation}
\begin{split}
 &\revision{\Gamma_{\rm fus}+\Gamma_{\pi d}+\Gamma_{\pi t}\simeq 1.2652~\mathrm{eV},} \\
 &\revision{\Gamma_{\rm full}=1.2490~\mathrm{eV}.}
 \label{eq:width-sum-check}
 \end{split}
\end{equation}
\revision{The sum exceeds the full width by about 0.0162~eV (1.30\%). For a single normalized eigenstate, the expectation values of the three imaginary potentials add exactly. In the isolated calculations, however, each channel has its own eigenstate. The difference in Eq.~\eqref{eq:width-sum-check} exceeds the fusion width itself, so subtracting the isolated absorption widths from the full width cannot reliably determine the fusion contribution.}

\begin{table*}[!t]
\centering
\caption{Ground-state widths and rates of $\pi^-dt$. \revision{The columns refer to the pion potentials in Table~\ref{tab:piN_5sets}. For set~$\pi\mathrm{B}$ we use $d$--$t$ set~B.} The absorption sum includes only the two isolated pion channels. The full calculation includes all three imaginary potentials. We estimate $P_{\rm fus}$ from the fusion and full rates in each column.}
\label{tab:decay rates and branching ratio}
\small\par\vspace{2pt}
\renewcommand{\arraystretch}{1.18}
\setlength{\tabcolsep}{4pt}
\begin{tabular*}{0.97\textwidth}{@{\extracolsep{\fill}}llrrrrr@{}}
\hline
Quantity & Unit & $\pi\mathrm{A}$ & $\pi\mathrm{B}$ & $\pi\mathrm{C}$ & $\pi\mathrm{D}$ & $\pi\mathrm{E}$ \\
\hline
\multicolumn{7}{@{}l}{\textit{Widths} $\Gamma$} \\
$d$--$t$ fusion & eV & 0.0081 & 0.0081 & 0.0078 & 0.0081 & 0.0075 \\
$\pi d$ absorption & eV & 0.6416 & 0.6425 & 0.6417 & 0.6431 & 0.6415 \\
$\pi t$ absorption & eV & 0.6144 & 0.6146 & 0.6141 & 0.6153 & 0.6155 \\
$\pi d+\pi t$ (isolated sum) & eV & 1.2560 & 1.2571 & 1.2558 & 1.2584 & 1.2570 \\
Full calculation & eV & 1.2478 & 1.2490 & 1.2479 & 1.2502 & 1.2495 \\
\hline
\multicolumn{7}{@{}l}{\textit{Rates} $\lambda$} \\
$d$--$t$ fusion & $10^{13}$~s$^{-1}$ & 1.233 & 1.236 & 1.190 & 1.233 & 1.143 \\
$\pi d$ absorption & $10^{14}$~s$^{-1}$ & 9.747 & 9.762 & 9.749 & 9.771 & 9.746 \\
$\pi t$ absorption & $10^{14}$~s$^{-1}$ & 9.334 & 9.338 & 9.330 & 9.347 & 9.351 \\
$\pi d+\pi t$ (isolated sum) & $10^{15}$~s$^{-1}$ & 1.9081 & 1.9100 & 1.9079 & 1.9118 & 1.9097 \\
Full calculation & $10^{15}$~s$^{-1}$ & 1.896 & 1.898 & 1.896 & 1.899 & 1.898 \\
\hline
Fusion fraction $P_{\rm fus}$ & $10^{-3}$ & 6.50 & 6.51 & 6.28 & 6.49 & 6.02 \\
\hline
\end{tabular*}
\end{table*}

\revision{We estimate $P_{\rm fus}\simeq\lambda_{\rm fus}/\lambda_{\rm full}$ from the rates in each column of Table~\ref{tab:decay rates and branching ratio}. For set~$\pi\mathrm{B}$, $\lambda_{\rm full}=1.898\times10^{15}$~s$^{-1}$ gives $P_{\rm fus}\simeq6.51\times10^{-3}$ and a lifetime of $5.27\times10^{-16}$~s. Across all five calculations, the full widths span 1.2478--1.2502~eV and the estimated fusion fractions span $(6.02\text{--}6.51)\times10^{-3}$.} The {free-$\pi$} weak-decay rate, approximately $3.84\times10^7$~s$^{-1}$~\cite{Pdg2026}, is negligible on this timescale.

\subsection{Molecular widths and pionic-atom comparison}

\begin{figure}[!htbp]
\centering
\includegraphics[width=0.49\textwidth]{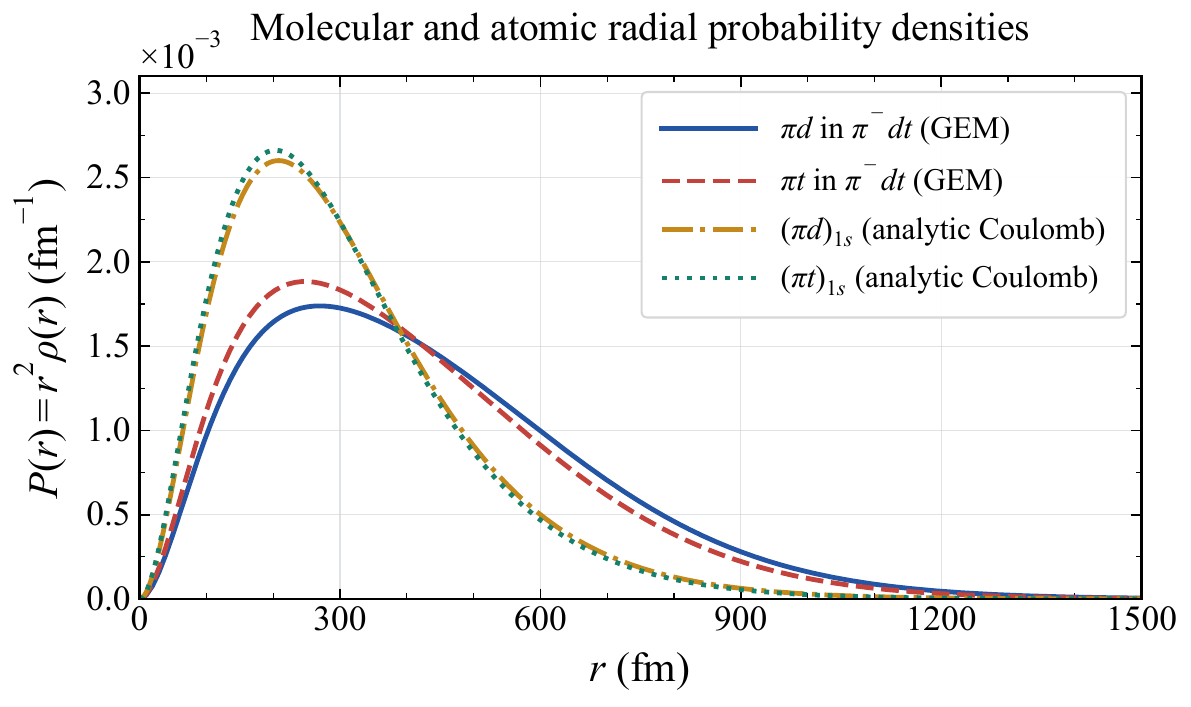}
\caption{\footnotesize Radial probability distributions $P_{\pi N}(r)=r^2\rho_{\pi N}(r)$ for the $\pi d$ and $\pi t$ coordinates in the $\pi^-dt$ ground state, compared with the analytic Coulomb $1s$ distributions of the isolated atoms. The blue solid and red dashed curves are the molecular GEM results for $\pi d$ and $\pi t$, respectively. The orange dash-dotted and green dotted curves are the corresponding atomic $1s$ references, including the reduced masses.}
\label{fig:pion-radial-comparison}
\end{figure}

To examine the relation between molecular and atomic {$\pi$} absorption, we first compare their {$\pi$}--nucleus radial distributions. Figure~\ref{fig:pion-radial-comparison} shows $P_{\pi N}(r)=r^2\rho_{\pi N}(r)$ for the $\pi d$ and $\pi t$ relative motion in the $\pi^-dt$ ground state, together with the corresponding two-body atomic $1s$ distributions. The molecular pair densities are defined by integrating over the spectator coordinate and the pair solid angle, analogously to Eq.~\eqref{eq:dt-pair-density}. The atomic references are the analytic nonrelativistic Coulomb distributions, $P_{1s}^{(\pi N)}(r)=4r^2a_{\pi N}^{-3}\exp(-2r/a_{\pi N})$, {with $a_{\pi N}=\hbar/(\alpha\,\mu_{\pi N}c)$ and $N=d,t$.} The resulting atomic length scales are $a_{\pi d}=208.16$~fm and $a_{\pi t}=203.37$~fm. All four curves use the normalization convention $\int_0^\infty P(r)\,dr=1$.

\revision{The molecular distributions in Fig.~\ref{fig:pion-radial-comparison} are broader than the atomic $1s$ distributions and peak at larger separations. Although the profiles overlap over much of the atomic length scale, absorption is sensitive to the first few femtometers. In this region the factor $r^2$ suppresses all four curves in the plot. To quantify the short-range overlap, we compare widths calculated with the same absorptive potential in the atom and in the molecule.}

We next assess how this absorption depends on the assumed interaction range using set~$\pi\mathrm{A}$ through set~$\pi\mathrm{E}$ of Table~\ref{tab:piN_5sets}. For each set, the imaginary depths are refitted to the same atomic $1s$ widths before the molecular calculation. Both parts of the $d$--$t$ nuclear optical potential are omitted in this scan, while all Coulomb interactions are retained. Table~\ref{tab:model_dep} lists the resulting molecular absorption widths and rates.

\revision{As $R_I$ increases from 1.2 to 2.0~fm, the absorption width rises from 1.2396 to 1.2429~eV, a change of 0.27\%. The corresponding rates range from $1.8833\times10^{15}$ to $1.8883\times10^{15}$~s$^{-1}$. For set~$\pi\mathrm{B}$ the width is 1.2408~eV with both pion potentials active and the $d$--$t$ nuclear interaction omitted. The sum of 1.2571~eV in Table~\ref{tab:decay rates and branching ratio} comes from two separate calculations, each retaining the real $d$--$t$ interaction and a single pion absorption potential.}

\begin{table}[!tbp]
\centering
\renewcommand{\arraystretch}{1.16}
\setlength{\extrarowheight}{0.6pt}
\setlength{\tabcolsep}{7pt}
\caption{Ground-state absorption widths and rates for the five absorptive {$\pi$-potential} sets of Table~\ref{tab:piN_5sets}. The $d$--$t$ nuclear optical potential is omitted in its entirety, while the Coulomb interactions are retained. \revision{Both pion absorption potentials act simultaneously, with $\lambda_{\rm absorb}=\Gamma_{\rm absorb}/\hbar$.}}
\label{tab:model_dep}
{\small
\par\vspace{2pt}
\begin{tabular}{lrr}
\hline
Set
& \shortstack{$\Gamma_{\rm absorb}$\\(eV)}
& \shortstack{$\lambda_{\rm absorb}$\\($10^{15}$ s$^{-1}$)} \\
\hline
$\pi\mathrm{A}$ & 1.2396 & 1.8833 \\
$\pi\mathrm{B}$ & 1.2408 & 1.8851 \\
$\pi\mathrm{C}$ & 1.2411 & 1.8856 \\
$\pi\mathrm{D}$ & 1.2420 & 1.8869 \\
$\pi\mathrm{E}$ & 1.2429 & 1.8883 \\
\hline
\end{tabular}
}
\end{table}

\begin{figure}[!htbp]
\centering
\includegraphics[width=0.49\textwidth]{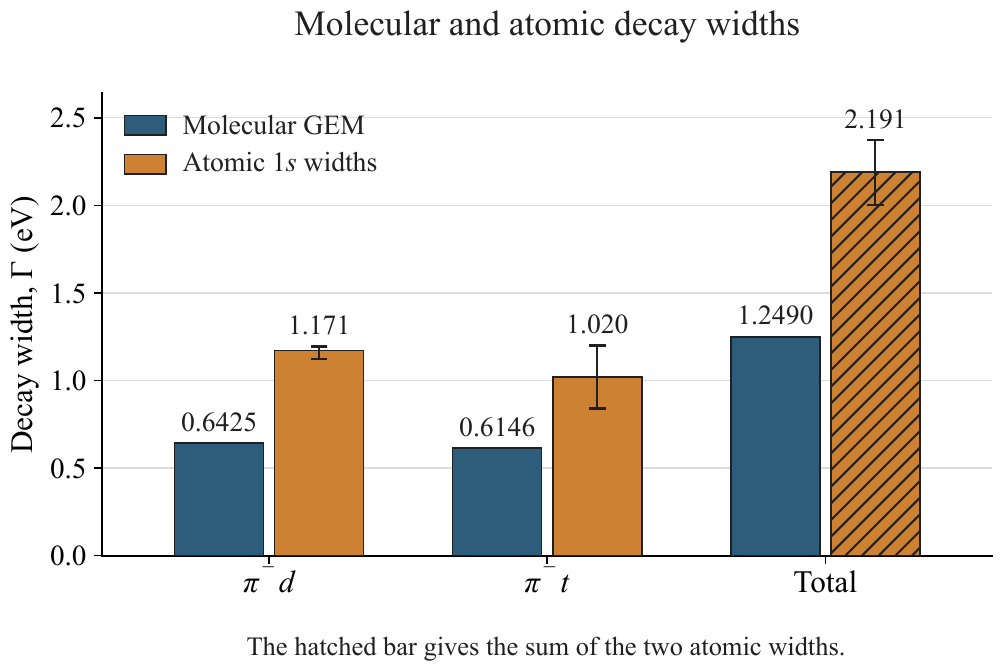}
\caption{\footnotesize Widths for the $\pi^-dt$ ground state, calculated with $d$--$t$ optical-potential set~B and {$\pi$-potential} set~$\pi\mathrm{B}$, compared with \revision{the atomic $1s$ widths used for calibration. The separately calculated molecular absorption widths are 0.6425 and 0.6146~eV. The full molecular width is 1.2490~eV. The hatched bar represents the sum of the two atomic reference widths. The upper and lower uncertainties of the sum are obtained separately by adding the corresponding uncertainties in quadrature, assuming independent inputs.}}
\label{fig:exp}
\end{figure}

{Fig.}~\ref{fig:exp} then compares the channel-isolated molecular widths from Table~\ref{tab:decay rates and branching ratio} with \revision{the atomic $1s$ widths used for calibration}~\cite{Strauch2010,Strauch2011,Bistirlich1976}. \revision{For set~$\pi\mathrm{B}$, the molecular $\pi d$ width is 0.6425~eV, or 54.9\% of the 1.171~eV atomic width. The $\pi t$ width is 0.6146~eV, or 60.3\% of the 1.020~eV atomic width. Since each absorption operator is held fixed between the two-body and three-body calculations, these ratios measure the reduction in the corresponding absorption-weighted pair densities in the molecule.}

\revision{The atomic sum of 2.191~eV is obtained by adding the two atomic reference widths. In the molecule, a single pion interacts with both nuclei. Its total decay width of 1.2490~eV follows from the full three-body eigenvalue and includes fusion.}

\revision{The molecular absorption widths are substantially reduced relative to the corresponding atomic widths. The small variation of 0.27\% in Table~\ref{tab:model_dep} indicates a weak sensitivity of the combined absorption width to the assumed potential range when the $d$--$t$ nuclear interaction is omitted. The uncertainties in the atomic calibration inputs remain to be investigated.}

\revision{An independent measurement of each absorption channel in $\pi^-dt$ could test the calculated change in short-range overlap and provide a complementary constraint on the corresponding pion--nucleus interaction. A measurement of the total rate alone would constrain only the combined absorption contribution once fusion is accounted for.}

\section{{Summary}}\label{summary}
We have {calculated} the bound-state structure and {intrinsic} competing decay of the {$J=v=0$} $\pi^-dt$ molecular ground state using {a nonadiabatic} three-body Gaussian Expansion Method. \revision{The calculation combines two calibrated interaction sectors within a unified three-body framework. The $d$--$t$ optical potentials are constrained by the low-energy fusion $S$ factor, while the purely absorptive $\pi d$ and $\pi t$ potentials are calibrated to the corresponding pionic-atom $1s$ widths.} {This construction makes the system useful for examining the interplay between $\pi$ absorption, three-body correlations, and the short-range $d$--$t$ fusion configuration.}

\revision{For $d$--$t$ set~B and pion set~$\pi\mathrm{B}$, we obtain $E_0=(-3917.47097-i\,0.62451)$~eV. The full width of 1.2490~eV corresponds to a lifetime of $5.27\times10^{-16}$~s. The isolated $\pi d$ and $\pi t$ absorption widths are 0.6425 and 0.6146~eV, respectively. Each absorption rate exceeds the fusion rate by nearly two orders of magnitude, leaving an estimated fusion branching fraction of $6.51\times10^{-3}$.}

{The} ground-state binding relative to the lowest atomic dissociation threshold is 379.80~eV, compared with 319.98~eV for $dt\mu$. {In the Coulomb-only comparison, the} $d$--$t$ pair density in {the pionic molecule} is {about} one order of magnitude larger in the nuclear-interaction region. {Consistently,} matched $d$--$t$ {potentials give} $\pi^-dt$ fusion {rates of $(1.143\text{--}1.237)\times10^{13}$~s$^{-1}$,} about 10.3--11.5 times the $dt\mu$ {rates}. \revision{Across the five full calculations, the estimated fusion branching fraction remains between 0.602\% and 0.651\%.}

\revision{The molecular $\pi d$ and $\pi t$ widths for set~$\pi\mathrm{B}$ are about 55\% and 60\% of their respective atomic $1s$ widths. The calibrated absorption operators thus sample smaller short-range overlaps in the correlated molecule. In the separate calculation with the $d$--$t$ nuclear interaction omitted, changing the absorption radius from 1.2 to 2.0~fm and refitting the depths changes the combined absorption width by only 0.27\%. The uncertainty in the atomic $\pi t$ width remains to be propagated to the molecular predictions.}

{The next calculations should establish basis convergence with respect to the Gaussian ranges and channel truncation, retain the same $d$--$t$ optical potential in all width comparisons, and include a real $\pi$--nucleus interaction constrained jointly by atomic shifts and widths. Calculations of $J=1$ states and near-threshold resonances, followed by a target-specific formation and cascade analysis, are also required to connect the conditional ground-state decay calculated here with an experimentally observable production yield.}

\begin{acknowledgments}
{This work was supported by National Natural Science Foundation of China (grant no. 12605218), ENN's Hydrogen-Boron Fusion Research Fund (grant no. 2026ENNHB01-025), and Natural Science Foundation of Jiangsu Province (grant no. BK20220122). Use of the computing resources at \href{www.syli.cloud}{Jiangsu Xilixi Technology} is gratefully acknowledged.}
\end{acknowledgments}

\makeatletter
\providecommand{\reviewbibcolor}{black}
\let\review@originalbibitem\bibitem
\let\review@originalbibinfo\bibinfo
\def\review@bibkey{}
\renewcommand{\bibitem}[2][]{%
  \def\review@bibkey{#2}%
  \review@originalbibitem[#1]{#2}%
}
\def\review@bibchange#1#2{\expandafter\def\csname review@bib@#1@#2\endcsname{}}
\review@bibchange{Strauch2010}{author}
\review@bibchange{Strauch2011}{author}
\review@bibchange{Bistirlich1976}{author}
\review@bibchange{Ritchie1991prl}{author}
\review@bibchange{Nagamine1998}{pages}
\review@bibchange{Serpico2004}{volume}
\protected\def\bibinfo#1#2{%
  \ifcsname review@bib@\review@bibkey @#1\endcsname
    \review@originalbibinfo{#1}{\textcolor{\reviewbibcolor}{#2}}%
  \else
    \review@originalbibinfo{#1}{#2}%
  \fi
}

\let\review@originalbibfield\bibfield
\def\review@title{title}
\def\review@newitem{Lee2002}
\protected\def\bibfield#1#2{%
  \def\review@field{#1}%
  \ifx\review@field\review@title
    \textcolor{\reviewbibcolor}{\review@originalbibfield{#1}{#2}}%
  \else
    \review@originalbibfield{#1}{#2}%
  \fi
}
\let\review@originalopen\BibitemOpen
\let\review@originalshut\BibitemShut
\def\BibitemOpen{\review@originalopen
  \ifx\review@bibkey\review@newitem \begingroup\color{\reviewbibcolor}\fi
}
\def\BibitemShut#1{%
  \ifx\review@bibkey\review@newitem \endgroup\fi
  \review@originalshut{#1}%
}
\makeatother

\bibliography{pion}

\begin{thebibliography}{99}

\bibitem{Kamimura1988}
M.~Kamimura, Phys.\ Rev.\ A {\bf 38}, 621 (1988).

\bibitem{Nagamine1998}
K.~Nagamine and M.~Kamimura, in \emph{Advances in Nuclear Physics}, Vol.~24,
eds.~J.~W.~Negele and E.~W.~Vogt (Plenum Press, New York, 1998), p.~150.

\bibitem{Froelich1992}
P.~Froelich, Adv.\ Phys.\ {\bf 41}, 405 (1992).

\bibitem{Ponomarev1990}
L.~I.~Ponomarev, Contemp.\ Phys.\ {\bf 31}, 219 (1990).

\bibitem{Breunlich1989}
W.~H.~Breunlich, P.~Kammel, J.~S.~Cohen, and M.~Leon,
Annu.\ Rev.\ Nucl.\ Part.\ Sci.\ {\bf 39}, 311 (1989).

\bibitem{Wu2024prc}
Q.~Wu and M.~Kamimura, Phys.\ Rev.\ C {\bf 109}, 054625 (2024).

\bibitem{Wu2026}
Q.~Wu, Z.-F.~Cui, and M.~Kamimura, Phys.\ Rev.\ C {\bf 113}, 034603 (2026).

\bibitem{Pdg2024}
S.~Navas \textit{et al.} (Particle Data Group), Phys.\ Rev.\ D {\bf 110}, 030001 (2024).

\bibitem{FroelichWallenius1995SPM}
P.~Froelich and J.~Wallenius, Phys.\ Rev.\ Lett. {\bf 75}, 2108 (1995), doi:10.1103/PhysRevLett.75.2108.

\bibitem{Yamashita2022SPM}
T.~Yamashita, Y.~Kino, K.~Okutsu, S.~Okada, and M.~Sato, Sci.\ Rep. {\bf 12}, 6393 (2022), doi:10.1038/s41598-022-09487-0.

\bibitem{Doede1963}
J.~H.~Doede, R.~H.~Hildebrand, M.~H.~Israel, and M.~R.~Pyka, Phys.\ Rev.\ {\bf 129}, 2808 (1963).

\bibitem{LeonBethe1962}
M.~Leon and H.~A.~Bethe, Phys.\ Rev.\ {\bf 127}, 636 (1962).

\bibitem{Strauch2011}
Th.~Strauch \textit{et al.}, Eur.\ Phys.\ J.\ A {\bf 47}, 88 (2011).

\bibitem{Strauch2009}
T.~Strauch, PhD thesis, Universit\"at zu K\"oln (2009).

\bibitem{Petitjean2001}
C.~Petitjean, Hyperfine Interact.\ {\bf 138}, 191 (2001).

\bibitem{Jonsell1999}
S.~Jonsell, J.~Wallenius, and P.~Froelich, Phys.\ Rev.\ A {\bf 59}, 3440 (1999).

\bibitem{Korobov1993}
V.~I.~Korobov, S.~I.~Vinitsky, and Yu.~A.~Kuperin, Phys.\ Lett.\ B {\bf 315}, 215 (1993).

\bibitem{Frolov2013}
A.~M.~Frolov, J.\ Phys.\ B {\bf 46}, 125001 (2013).

\bibitem{Kilic2004}
S.~Kilic, J.-P.~Karr, and L.~Hilico, Phys.\ Rev.\ A {\bf 70}, 042506 (2004).

\bibitem{Strauch2010}
Th.~Strauch \textit{et al.}, Phys.\ Rev.\ Lett.\ {\bf 104}, 142503 (2010).

\bibitem{Bistirlich1976}
J.~A.~Bistirlich \textit{et al.}, Phys.\ Rev.\ Lett.\ {\bf 36}, 942 (1976).

\bibitem{Hiyama2003GEM}
E.~Hiyama, Y.~Kino, and M.~Kamimura, Prog.\ Part.\ Nucl.\ Phys.\ {\bf 51}, 223 (2003).

\bibitem{Serpico2004}
P.~D.~Serpico, S.~Esposito, F.~Iocco, G.~Mangano, G.~Miele, and
O.~Pisanti, J. Cosmol. Astropart. Phys. {\bf 2004}, 010 (2004).

\bibitem{Ritchie1981}
B.~G.~Ritchie \textit{et al.}, Phys.\ Rev.\ C {\bf 24}, 552 (1981).

\bibitem{Ritchie1991prl}
B.~G.~Ritchie \textit{et al.}, Phys.\ Rev.\ Lett.\ {\bf 66}, 568 (1991).

\bibitem{Drochner1996}
M.~Drochner \textit{et al.}, Phys.\ Rev.\ Lett.\ {\bf 77}, 454 (1996).

\bibitem{EricsonEricson1966}
M.~Ericson and T.~E.~O.~Ericson, Ann.\ Phys.\ (N.Y.) {\bf 36}, 323 (1966).

\bibitem{EricsonWeise1988}
T.~E.~O.~Ericson and W.~Weise, \emph{Pions and Nuclei},
International Series of Monographs on Physics Vol.~74 (Clarendon Press, Oxford, 1988).

\bibitem{KamimuraKino2023}
M.~Kamimura, Y.~Kino, and T.~Yamashita, Phys.\ Rev.\ C {\bf 107}, 034607 (2023).

\bibitem{Bogdanova1981}
L.~N.~Bogdanova, V.~E.~Markushin, and V.~S.~Melezhik,
Zh.\ Eksp.\ Teor.\ Fiz.\ {\bf 81}, 829 (1981) [Sov.\ Phys.\ JETP {\bf 54}, 442 (1981)].

\bibitem{Bogdanova1989}
L.~N.~Bogdanova, V.~E.~Markushin, V.~S.~Melezhik, and L.~I.~Ponomarev,
Yad.\ Fiz.\ {\bf 50}, 1365 (1989) [Sov.\ J.\ Nucl.\ Phys.\ {\bf 50}, 848 (1989)].

\bibitem{Jeziorski1991}
B.~Jeziorski, K.~Szalewicz, A.~Scrinzi, X.~Zhao, R.~Moszynski, W.~Kolos, and A.~Velenik,
Phys.\ Rev.\ A {\bf 43}, 1640(R) (1991).

\bibitem{Hu1994}
C.~Y.~Hu, G.~M.~Hale, and J.~S.~Cohen, Phys.\ Rev.\ A {\bf 49}, 4481 (1994).

\bibitem{Menshikov1988}
L.~I.~Men'shikov, Sov.\ Phys.\ Usp.\ {\bf 31}, 665 (1988).

\bibitem{Menshikov1987}
L.~I.~Men'shikov, L.~I.~Ponomarev, T.~A.~Striz, and M.~P.~Faifman,
Zh.\ Eksp.\ Teor.\ Fiz.\ {\bf 92}, 1173 (1987) [Sov.\ Phys.\ JETP {\bf 65}, 656 (1987)].

\bibitem{Filippone1986}
B.~W.~Filippone, Annu.\ Rev.\ Nucl.\ Part.\ Sci.\ {\bf 36}, 717 (1986).

\bibitem{Jones1986}
S.~E.~Jones, Nature {\bf 321}, 127 (1986).

\bibitem{Jackson1957}
J.~D.~Jackson, Phys.\ Rev.\ {\bf 106}, 330 (1957).

\bibitem{Bosch1992fusion}
H.-S.~Bosch and G.~M.~Hale, Nucl.\ Fusion {\bf 32}, 611 (1992).

\bibitem{Zhang2025}
F.~Zhang \textit{et al.}, Nat.\ Phys.\ {\bf 21}, 1050 (2025).

\bibitem{Calvin2026}
L.~Calvin \textit{et al.}, Plasma Phys.\ Control.\ Fusion {\bf 68}, 035015 (2026).

\bibitem{Terzani2025}
D.~Terzani \textit{et al.}, Phys.\ Rev.\ Accel.\ Beams {\bf 28}, 103401 (2025).

\bibitem{Moustaizis2016}
S.~D.~Moustaizis \textit{et al.}, High Power Laser Sci.\ Eng.\ {\bf 4}, e42 (2016).

\bibitem{Atzeni2004}
S.~Atzeni and J.~Meyer-ter-Vehn, \emph{The Physics of Inertial Fusion}
(Clarendon Press, Oxford, 2004).

\end{thebibliography}

\end{document}